\documentclass[11pt]{article}

\usepackage{amsmath}
\usepackage{amssymb}
\usepackage{amsthm}
\usepackage{booktabs}
\usepackage{graphicx}
\usepackage{float}
\usepackage[margin=1in]{geometry}
\usepackage{xcolor}
\usepackage[ruled,vlined]{algorithm2e}
\usepackage{tikz}
\usepackage[T1]{fontenc}
\usepackage[utf8]{inputenc}
\usepackage{lmodern}
\usepackage[authoryear,round]{natbib}
\usepackage{xurl}
\usepackage[hidelinks]{hyperref}
\usepackage{microtype}
\usetikzlibrary{positioning,arrows.meta,calc}
\DontPrintSemicolon

\providecommand{\Cpi}{\widehat{C}_{\mathrm{pi}}}
\providecommand{\Cos}{\widehat{C}_{\mathrm{os}}}
\providecommand{\IF}{\mathrm{IF}}
\providecommand{\E}{\mathbb{E}}
\providecommand{\ind}{\mathbf{1}}
\providecommand{\sign}{\operatorname{sign}}
\providecommand{\Tc}{\mathcal{T}}
\providecommand{\Tst}{\mathcal{T}^{\star}}
\theoremstyle{plain}
\newtheorem{theorem}{Theorem}
\newtheorem{proposition}[theorem]{Proposition}
\theoremstyle{definition}
\newtheorem{assumption}{Assumption}
\theoremstyle{remark}
\newtheorem{remark}{Remark}
\title{Counterfactual Compensation Policy}
\author{Yujia Liu\\ University of Southern California\\ \texttt{yliu8883@usc.edu}
\and
Zijun Gao\\ University of Southern California\\ \texttt{zijungao@marshall.usc.edu}}
\date{}
\begin{document}

\maketitle

\begin{abstract}

Interventions may have unintended effects that call for compensation. 
We aim to seek a compensation policy that eliminates the difference between each individual's compensated outcomes with and without the intervention, one of which is counterfactual. However, individual counterfactual outcomes are generally not identifiable, and therefore we instead match the compensated outcome distributions identifiable under a monotone latent variable model. As policies satisfying this distributional constraint are not unique, we seek one that minimizes the expected absolute adjustment, and the resulting optimization reduces to an isotonic regression problem. We estimate the cost of the optimal policy using a cross-fitted one-step estimator that removes the first-order bias of the plug-in estimator. We apply our method to offset the effects of New York City's congestion pricing on Uber driver pay, and the estimated compensation policy costs 5.8 cents per trip on average, with larger payments for higher-paying trips and off-peak trips.
\end{abstract}

\section{Introduction}\label{sec:introduction}

A change in a rule, technology, or economic environment can affect individuals differently.
For example, New York's congestion pricing, which since January 5, 2025 charges \$1.50 on every app-based for-hire trip that touches Manhattan's Central Business District \citep{mtafhv}, can change the pay of drivers on these trips.
Such changes raise fairness concerns and create demand for compensation.
Related problems include pay-equity remediation \citep{aonpayequity}, wage-loss insurance following displacement \citep{marylandtaa}, and consumer redress for overcharges \citep{ftc2022amg}.

\begin{figure}[t]
    \centering
    \includegraphics[width=0.95\textwidth]{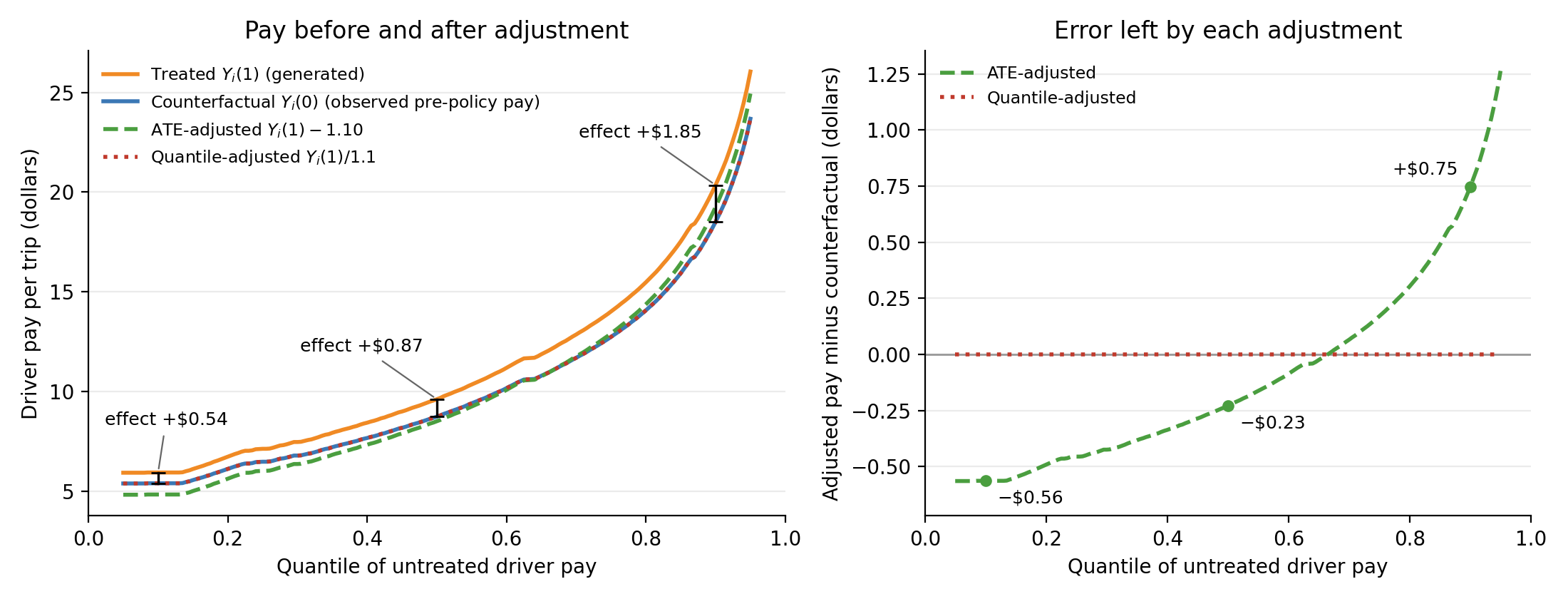}
    \caption{ATE-based and quantile-based adjustment in a hypothetical example built on the New York data.
    The untreated pay $Y_i(0)$ is the observed driver pay on $605{,}490$ Uber trips inside the CBD before congestion pricing, and the treated pay is generated as $Y_i(1)=1.1\,Y_i(0)$, so the ATE is \$1.10.
    Left: pay by quantile of untreated pay (5th to 95th percentile), before and after each adjustment.
    Right: adjusted pay minus $Y_i(0)$.
    Subtracting \$1.10 from every trip restores the mean but not the individual counterfactual pay: it takes \$0.56 too much at the 10th percentile and \$0.75 too little at the 90th.
    The quantile adjustment recovers $Y_i(0)$ on every trip.
   }
    \label{fig:intro-ate-quantile}
\end{figure}

A natural benchmark subtracts the average treatment effect (ATE) from every individual, as when antitrust damages are measured by an average overcharge \citep{mccrary2014measuring}.
When effects differ across individuals, this restores the mean but not individual outcomes.
For example, suppose treatment raises the pre-period pay on every Uber trip inside the CBD by 10\%, so pay at the 10th, 50th, and 90th percentiles rises from \$5.40, \$8.74, and \$18.50 to \$5.94, \$9.61, and \$20.35, and the ATE is \$1.10.
Subtracting \$1.10 yields \$4.84, \$8.51, and \$19.25, over-adjusting low-pay trips and under-adjusting high-pay trips (Figure~\ref{fig:intro-ate-quantile}).

Let $Y_i(1)$ and $Y_i(0)$ be individual $i$'s potential outcomes with and without treatment; the unfairness $i$ experiences is $Y_i(1)-Y_i(0)$.
We seek adjustments $\Tc_1$ and $\Tc_0$ of outcomes with and without treatment that achieve individual balance, $\Tc_1\{Y_i(1)\}=\Tc_0\{Y_i(0)\}$ for every $i$.

Because only one potential outcome is observed, $Y_i(1)-Y_i(0)$ is generally not identified \citep{holland1986statistics}.
Under weak assumptions, at most the distributions of both potential outcomes are identified.
This is less than individual differences, since many joint distributions share these marginals and imply different individual adjustments, but more than the moments, such as the ATE, used above.
We therefore seek adjustments that match the distributions, $\Tc_1\{Y(1)\}\overset{d}{=}\Tc_0\{Y(0)\}$; each such policy achieves individual balance under some joint distribution consistent with the observations.

Among these policies, we choose the one that changes outcomes the least, in the spirit of minimum-distortion repair in algorithmic fairness \citep{gordaliza2019obtaining,chzhen2020fair}.
We measure the change by the expected absolute adjustment, which for monetary outcomes is the gross transfer per individual and links the problem to optimal transport under absolute-distance cost \citep{santambrogio2015optimal}.
We call the resulting rule a compensation policy.
When covariates $L$ are observed, we require the adjusted potential outcomes to have the same distribution given $L$ and let the adjustments depend on $L$.

For repeated cross-sections, we identify the potential-outcome distributions given $L$ under a monotone latent-variable model \citep{athey2006identification}, and the policy solves a stochastic optimization problem that reduces to an $L^1$ isotonic regression indexed by $L$.
Because the plug-in estimator of the optimal cost is biased upward, we develop a cross-fitted one-step estimator that corrects it by the influence function, removing the first-order bias and yielding a variance estimate.

We apply the method to Uber trips before and after New York's congestion pricing, with treated trips inside the charged zone, control trips in a nearby neighborhood outside it, driver pay per trip as the outcome, and trip miles and peak status as covariates.
The estimated cost is $5.8$ cents per trip.
The adjustments fall almost entirely on control trips and rise with the pay quantile, so a uniform payment cannot reproduce them.
At equal miles, control trips are compensated more off-peak; we conjecture that off-peak demand for app-based trips inside the zone rises more, because travelers then have fewer alternatives to driving their own car or taking public transit.

\subsection{Literature}

\subsubsection{Compensation policies}

Compensation has a long history in welfare economics, with
\citet{kaldor1939welfare,hicks1939foundations} studying whether the gains
from economic change can compensate its losses.
\citet{dixit1986gains} study compensation through taxes and subsidies when
lump-sum transfers are unavailable.
\citet{martini2007role} reviews compensation in policy reform and
distinguishes it from assistance intended to facilitate adjustment.
More directly, \citet{schulz2023generalized} derive tax reforms that
compensate welfare losses under distortionary taxation and
general-equilibrium responses.

At the intersection of causal inference and welfare economics,
\citet{finkelstein2020welfare} combine causal estimates with willingness
to pay and government costs to evaluate welfare, rather than construct
outcome-restoring transfers.
\citet{fleurbaey2013ex} distinguish ex ante evaluation of opportunities
from ex post compensation for circumstances among individuals exerting
the same effort, illustrating that compensation need not eliminate all
observed differences.
Our contribution is to formulate compensation relative to a causal
outcome benchmark when individual counterfactual differences are not
identified, without equating distributional restoration with individual
welfare restoration.

\subsubsection{Partial identification}
\label{sec:lit:partial-identification}

\citet{fan2010sharp} derive sharp bounds on treatment-effect
distributions from potential-outcome marginals and show how covariates
can tighten these bounds.
\citet{vansteelandt2014structural} review structural distribution models,
distinguishing transformations that reproduce counterfactual
distributions from rank-preserving models that identify individual
counterfactual outcomes.
\citet{lok2017mimicking} constructs variables that mimic conditional
counterfactual distributions without assuming deterministic individual
treatment effects.
Particularly closely related, \citet{balakrishnan2025conservative}
select counterfactual joint laws that minimize treatment-effect
functionals subject to identified marginals, obtaining quantile-based
constructions for univariate outcomes.
Our contribution is to use the identified distributional implications
of an individual compensation objective to define a feasible policy
class and select a minimum-cost implementable rule, without interpreting
the selected coupling as the true individual counterfactual pairing.

\subsubsection{Optimal transport}
\label{sec:lit:transport}

\citet{peyre2019computational} review optimal transport, including
quantile transport for one-dimensional convex displacement costs.
\citet{delara2024transport} formulate counterfactual models as couplings
and study their relationship with structural causal models.
\citet{charpentier2023optimal} use optimal transport to construct
counterfactual comparisons that account for coordinated changes in
covariates.
\citet{delara2025matching} examine when statistical transport maps admit
causal counterfactual interpretations.
\citet{gao2024bridging} formulate causal partial-identification problems
through multi-marginal optimal transport.
\citet{lin2025tightening} develop covariate-aware transport methods that
tighten causal bounds, while \citet{lin2026statistical} establish
inference for conditional-transport bounds under smoothness and
quadratic-cost assumptions.

Related work uses transport for minimum-distortion distributional
repair: \citet{gordaliza2019obtaining} study fairness through transport
to Wasserstein barycenters.
\citet{chzhen2020fair} characterize optimal regression under demographic
parity using Wasserstein barycenters.
\citet{plecko2020fair} develop quantile-preserving data adaptation in a
causal fairness framework.
\citet{generali2026counterfactually} derive barycentric quantile rules
and finite-sample guarantees under a counterfactual-fairness formulation.
\citet{nutz2022directional} study transport under an ordering constraint,
which is relevant to reimbursement-only policies.
Our contribution is to derive transport objectives and constraints from
counterfactual compensation, including common versus covariate-specific
rules and, in the two-sided formulation, common distributional changes
rather than equal outcome levels.

\subsubsection{Changes-in-changes}
\label{sec:lit:cic}

\citet{athey2006identification} identify counterfactual outcome
distributions under monotone latent-variable representations and
stability restrictions, considering treated and untreated recipient
populations under the corresponding assumptions.
\citet{melly2015changes} develop a covariate-adjusted version of the
changes-in-changes model.
\citet{torous2024optimal} connect nonlinear difference-in-differences
with optimal transport and extend the framework to multivariate
outcomes.
\citet{sun2025debiased} develop orthogonal, semiparametrically efficient
estimators for average and distributional causal effects in an extended
changes-in-changes framework for panel data.
More broadly, \citet{chernozhukov2013inference} develop estimation and
inference methods for counterfactual distributions and their
functionals.
\citet{gunsilius2023distributional} construct counterfactual
distributions using distributional synthetic controls.
\citet{athey2021policy} study learning decision rules from observational
data under restrictions on the policy class.
Our contribution starts from counterfactual compensation and focuses on
the resulting policy and its cost, with changes-in-changes providing one
identification strategy and distributional matching and transport
arising from the identified implications of the compensation objective.

\section{Problem formulation}\label{sec:problem}
 
We formulate the compensation policy problem for repeated cross-sectional data, the structure of the trip records in our application, first without covariates and then conditionally on covariates $L$, which may be continuous.

\subsection{Setup}\label{sec:problem:setup}
 
Following \citet{athey2006identification}, consider two groups, indexed by $g \in \{0, 1\}$, two time periods, indexed by
$t \in \{0, 1\}$, and a treatment indicator $w \in \{0, 1\}$. For unit $i$, let
$G_i$ be its group, $T_i$ its period, and $Y_i(t, w)$ its potential outcome at
time $t$ under treatment level $w$; only one of the four potential outcomes is
observed.\footnote{In repeated cross-sectional data, different units are
observed in different periods; in panel data, the same units are observed in
every period.} The treatment is applied only to units with $G_i = 1$ at
$T_i = 1$, so $Y_i = Y_i(0, 0)$ for $T_i = 0$, $Y_i = Y_i(1, 0)$ for
$(G_i,T_i)=(0,1)$, and $Y_i = Y_i(1, 1)$ for $(G_i,T_i)=(1,1)$.
The treatment has no distributional effect if, for $g\in\{0,1\}$,
\begin{equation}
\label{eq:null-unc}
Y_i(1, 1) \mid G_i = g \;\overset{d}{=}\; Y_i(1, 0) \mid G_i = g.
\end{equation}

We also observe covariates $L_i$ that are not affected by the treatment and
whose distribution within each group does not change between periods, so the
data are $W_i=(Y_i,G_i,T_i,L_i)$. The conditional counterpart of
\eqref{eq:null-unc} is, for $g\in\{0,1\}$,
\begin{equation}
\label{eq:null}
Y_i(1,1)\mid G_i=g,\,L_i=l
\;\overset{d}{=}\;
Y_i(1,0)\mid G_i=g,\,L_i=l
\qquad\text{for all }l.
\end{equation}
 
We write $F_{gt}(\cdot\mid l)$ for the conditional CDF of the untreated potential
outcome $Y(t,0)$ given $(G,L)=(g,l)$, and $G_{11}(\cdot\mid l)$ for the
conditional CDF of the observed treated--post outcome given $L=l$, with densities
$f_{gt}(\cdot\mid l)$ and $g_{11}(\cdot\mid l)$; omitting $L$ throughout returns
the marginal CDFs $F_{gt}$ and $G_{11}$ of \eqref{eq:null-unc}. Let
$\pi_g=P(G=g\mid T=1)$ and write $\mathbb{E}[\cdot\mid g,t]$ for
$\mathbb{E}[\cdot\mid G=g,T=t]$.

\subsection{CIC representation}\label{sec:problem:cic}
 
We impose the changes-in-changes (CIC) model of \citet{athey2006identification}, conditionally on the covariates.

\begin{assumption}[Conditional CIC model]\label{ass:cic}
\begin{enumerate}
\item[(i)] $Y_i(t,0)=h(U_i,t,L_i)$ for $t\in\{0,1\}$, where $U_i$ is an unobserved scalar and $h(u,t,l)$ is unknown and strictly increasing in $u$ for each $(t,l)$. Likewise, $Y_i(1,1)=h_1(U_i,L_i)$ with $h_1(u,l)$ unknown and strictly increasing in $u$ for each $l$.
\item[(ii)] $U_i\perp\!\!\!\perp T_i\mid G_i,L_i$.
\item[(iii)] For each $l$, $U_i\mid G_i=g,L_i=l$ is continuously distributed for $g\in\{0,1\}$, with the same support in both groups.
\end{enumerate}
\end{assumption}

Under (i), units with the same $U$ and $L$ have the same untreated outcomes in both periods, whatever their group.

\begin{proposition}\label{prop:cic}
Under Assumption~\ref{ass:cic}, for each $l$,
\[
Y_i(1,0)\mid G_i=1,\,L_i=l
\;\overset{d}{=}\;
F_{01}^{-1}\bigl(F_{00}(Y_i\mid l)\mid l\bigr)
\,\big|\,(G_i,T_i)=(1,0),\,L_i=l,
\]
so the null \eqref{eq:null} is equivalent to
\begin{equation}
\label{eq:null-cic}
Y_i\,\big|\,(G_i,T_i)=(1,1),\,L_i=l
\;\overset{d}{=}\;
F_{01}^{-1}\bigl(F_{00}(Y_i\mid l)\mid l\bigr)
\,\big|\,(G_i,T_i)=(1,0),\,L_i=l,
\end{equation}
which involves only identified distributions. Without covariates, \eqref{eq:null-unc} is equivalent to
\begin{equation}
\label{eq:null-cic-unc}
Y_i \mid (G_i, T_i) = (1, 1)
\;\overset{d}{=}\; F_{01}^{-1}(F_{00}(Y_i)) \mid (G_i, T_i) = (1, 0).
\end{equation}
\end{proposition}

The proof is given in Appendix~\ref{app:cic}.

\section{Compensation policy}\label{sec:problem:compensation}

Instead of testing \eqref{eq:null}, we seek maps $\Tc_0(\cdot\mid l)$ and $\Tc_1(\cdot\mid l)$, applied to the post-period outcomes of control and treated units with covariate $l$, that remove the distributional effect while changing outcomes as little as possible.
The cost of a policy is the expected absolute adjustment
\[
\E\bigl[\,|\Tc_G(Y\mid L)-Y|\;\big|\;T=1\,\bigr]
=\pi_1\,\E\bigl[|\Tc_1(Y\mid L)-Y|\mid 1,1\bigr]
+\pi_0\,\E\bigl[|\Tc_0(Y\mid L)-Y|\mid 0,1\bigr].
\]
We require the adjusted outcomes to satisfy the conditional null \eqref{eq:null}.
For each $l$, write $\widetilde F_{01}(\cdot\mid l)$ for the CDF of $\Tc_0(Y\mid l)$ given $(G,T,L)=(0,1,l)$.

\begin{proposition}\label{prop:constraint}
Let Assumption~\ref{ass:cic} hold and let $\Tc_0(\cdot\mid l)$ and $\Tc_1(\cdot\mid l)$ be nondecreasing for each $l$.
The adjusted outcomes satisfy \eqref{eq:null}, that is, $\Tc_1\{Y_i(1,1)\mid l\}\mid G_i=g,L_i=l\overset{d}{=}\Tc_0\{Y_i(1,0)\mid l\}\mid G_i=g,L_i=l$ for $g\in\{0,1\}$ and all $l$, if and only if
\begin{equation}
\label{eq:compensation-constraint}
\Tc_1(Y\mid l)\,\big|\,(G,T)=(1,1),\,L=l
\;\overset{d}{=}\;
\widetilde F_{01}^{-1}\bigl(F_{00}(Y\mid l)\mid l\bigr)
\,\big|\,(G,T)=(1,0),\,L=l
\qquad\text{for all }l.
\end{equation}
\end{proposition}

For $g=1$, the proof applies Proposition~\ref{prop:cic} to the adjusted untreated outcomes $\Tc_0\{h(U,1,L)\mid L\}$; the argument at $t=1$ uses only that $\Tc_0(\cdot\mid l)$ is nondecreasing.
There is no loss in restricting both maps to be nondecreasing: for any target law $\widetilde F_{01}(\cdot\mid l)$, the nondecreasing map $\widetilde F_{01}^{-1}(F_{01}(\cdot\mid l)\mid l)$ pushes $F_{01}(\cdot\mid l)$ forward to $\widetilde F_{01}(\cdot\mid l)$ and minimizes $\E[|\Tc_0(Y\mid l)-Y|\mid 0,1,l]$ among all maps that do \citep{santambrogio2015optimal}, and similarly for $\Tc_1$.
For nondecreasing maps, \eqref{eq:compensation-constraint} holds if and only if
\begin{equation}
\label{eq:T0T1}
\Tc_0(x\mid l)=\Tc_1\bigl(H(x,l)\mid l\bigr)
\end{equation}
on the support of $F_{01}(\cdot\mid l)$ (Remark~\ref{rem:bridge}), with the bridge
\begin{equation}
\label{eq:H}
H(x,l)=G_{11}^{-1}\bigl(F_{10}\bigl(F_{00}^{-1}(F_{01}(x\mid l)\mid l)\mid l\bigr)\mid l\bigr).
\end{equation}
For control units, $Y_i(1,1)\mid G_i=0,L_i=l\overset{d}{=}H(Y_i,l)\mid(G_i,T_i)=(0,1),L_i=l$ (Appendix~\ref{app:cic}), so \eqref{eq:T0T1} also gives the condition for $g=0$: the policy ensures no effect in both groups.
The policy is determined by the treated map $\Tc_1$, and Section~\ref{sec:method:opt} solves for it.

\begin{remark}[The bridge]\label{rem:bridge}
For nondecreasing maps, $\widetilde F_{01}^{-1}(u\mid l)=\Tc_0(F_{01}^{-1}(u\mid l)\mid l)$ and the quantile function of the left side of \eqref{eq:compensation-constraint} is $\Tc_1(G_{11}^{-1}(u\mid l)\mid l)$.
Matching quantiles in \eqref{eq:compensation-constraint} gives
$\Tc_1(G_{11}^{-1}(u\mid l)\mid l)=\Tc_0\bigl(F_{01}^{-1}(F_{00}(F_{10}^{-1}(u\mid l)\mid l)\mid l)\mid l\bigr)$ for $u\in(0,1)$.
Setting $x=F_{01}^{-1}(F_{00}(F_{10}^{-1}(u\mid l)\mid l)\mid l)$ gives $G_{11}^{-1}(u\mid l)=H(x,l)$, hence \eqref{eq:T0T1}.
\end{remark}

\begin{remark}[Policies that ignore the covariate]\label{rem:no-cov}
In general, a policy whose maps do not depend on $l$ cannot satisfy \eqref{eq:compensation-constraint}.
By \eqref{eq:T0T1}, it would need $\Tc_1(H(x,l))$ to be the same for every $l$, which fails for a strictly increasing $\Tc_1$ whenever $H(\cdot,l)$ varies with $l$.
\end{remark}

\section{Method}\label{sec:method}

\subsection{Optimization problem}\label{sec:method:opt}

By Section~\ref{sec:problem:compensation}, any feasible pair of increasing maps
satisfies $\Tc_0(x\mid l)=\Tc_1(H(x,l)\mid l)$, so the compensation policy is
determined by the treated map alone. Write $\Tc=\Tc_1$ and
$R=GY+(1-G)\,H(Y,L)$, so that $R=Y$ for treated units and $R=H(Y,L)$ for control
units. The optimal cost is
\begin{equation}
\label{eq:C}
C(P)=\min_{\Tc(\cdot\mid l)\uparrow}M(\Tc,P),\qquad
M(\Tc,P)=\E\bigl[\,|\Tc(R\mid L)-Y|\;\big|\;T=1\,\bigr],
\end{equation}
where the minimum is over families of nondecreasing maps indexed by $l$. The map
at $l$ affects only units with $L=l$, so the program decouples across $l$:
\begin{equation}
\label{eq:C-T1}
C(P)=\E\bigl[C(L;P)\mid T=1\bigr],\qquad
C(l;P)=\min_{\Tc(\cdot\mid l)\uparrow}
\E\bigl[\,|\Tc(R\mid l)-Y|\;\big|\;T=1,L=l\,\bigr].
\end{equation}
For each $l$, $C(l;P)$ is an $L^1$ isotonic regression of $Y$ on $R$ in the
post-period population at $L=l$. We denote its minimizer by $\Tst(\cdot\mid l)$,
and the control map is $\Tc_0^{\star}(x\mid l)=\Tst(H(x,l)\mid l)$.

On a sample, we localize with kernel weights. Given $H$ and an evaluation
point $l_0$, we solve
\begin{equation}
\label{eq:isotonic}
\min_{\Tc(\cdot\mid l_0)\uparrow}
\sum_{i:T_i=1}K_h(L_i-l_0)\,\bigl|\Tc(R_i\mid l_0)-Y_i\bigr|
\end{equation}
over a grid of $l_0$. A minimizer is obtained by weighted pool-adjacent-violators:
the units are sorted by $R_i$, adjacent blocks that violate monotonicity are
merged, and each block is assigned the weighted median of its $Y_i$. Linear
interpolation across block knots gives a nondecreasing
$\widehat\Tst(\cdot\mid l_0)$, and
$\widehat\Tc_0(x\mid l_0)=\widehat\Tst(H(x,l_0)\mid l_0)$. Per-quantile
adjustments are read off within each slice,
\[
\theta_1(q\mid l)=\widehat\Tst\bigl(\widehat G_{11}^{-1}(q\mid l)\,\big|\,l\bigr)-\widehat G_{11}^{-1}(q\mid l),
\qquad
\theta_0(q\mid l)=\widehat\Tc_0\bigl(\widehat F_{01}^{-1}(q\mid l)\,\big|\,l\bigr)-\widehat F_{01}^{-1}(q\mid l),
\]
and are summarized marginally over $L$ when reported. The estimation of $H$ is
given in Section~\ref{sec:method:kernel}.

\subsection{Kernel estimation of the conditional nuisances}\label{sec:method:kernel}

We estimate the conditional nuisances by kernel smoothing in $l$. Let
$K_h(u)=k(u/h)/h$ with a Gaussian kernel $k$, let
$\mathcal I_{gt}=\{i:G_i=g,\,T_i=t\}$, and let
\[
w_i^{gt}(l)=\frac{K_{h}(L_i-l)}{\sum_{j\in\mathcal I_{gt}}K_{h}(L_j-l)},
\qquad i\in\mathcal I_{gt}.
\]
The conditional CDFs are kernel-weighted empirical CDFs,
\[
\widehat F_{gt}(y\mid l)=\sum_{i\in\mathcal I_{gt}}w_i^{gt}(l)\,\ind\{Y_i\le y\},
\]
and $\widehat G_{11}(\cdot\mid l)$ is defined in the same way; inverting them and
substituting into \eqref{eq:H} gives $\widehat H(\cdot,l)$. The conditional
densities are kernel-weighted density estimates on the log scale,
\[
\widehat f_{gt}(y\mid l)=\frac{1}{y\,h_Y}\sum_{i\in\mathcal I_{gt}}w_i^{gt}(l)\,
\phi\Bigl(\frac{\log y-\log Y_i}{h_Y}\Bigr),
\]
with $\phi$ the standard normal density, and the cell propensities are
\[
\widehat e_{gt}(l)=\frac{\sum_{i\in\mathcal I_{gt}}K_{h}(L_i-l)}{\sum_{i=1}^N K_{h}(L_i-l)}.
\]
The bandwidths $h$ and $h_Y$ are chosen by Silverman's rule and are of order
$n^{-1/5}$.

\subsection{Plug-in estimation and inference}\label{sec:method:est}

We estimate the optimal value $C(P)$ in \eqref{eq:C} from a repeated cross-section $\{W_i=(Y_i,G_i,T_i,L_i)\}_{i=1}^N$. 
In this section, we consider the plug-in $\Cpi$, which substitutes estimated conditional distributions
into $H$ and into $M(\,\cdot\,,P)$ and then solves the isotonic problem of
Section~\ref{sec:method:opt}.

The nuisances are the conditional CDFs $F_{gt}(\cdot\mid l)$ and
$G_{11}(\cdot\mid l)$, the bridge $H(\cdot,l)$ in \eqref{eq:H}, the conditional
densities $f_{gt}(\cdot\mid l)$ and $g_{11}(\cdot\mid l)$, the cell propensities
$e_{gt}(l)=P(G=g,T=t\mid L=l)$, the group shares $\pi_g$, and the transport map
$\Tst$ with its derivative. Write $\widehat\eta$ for their estimates. The
conditional CDFs, densities and propensities are estimated as in
Section~\ref{sec:method:kernel}, and $\pi_g$ by the empirical post-period group
frequencies. Given $\widehat H$, \eqref{eq:isotonic} yields $\widehat\Tst$, and
$\partial_x\widehat\Tst(x\mid l)$ is obtained by smoothed numerical
differentiation of each fitted slice. Implementation details are given in
Appendix~\ref{app:sim}.

The plug-in $\Cpi$ is a nonsmooth functional of the data: it composes estimated
conditional quantile functions in $\widehat H$, solves an isotonic regression,
and averages absolute adjustments. A central limit theorem for $\Cpi$ with an
analytic variance is therefore not available, and we estimate its standard
error by a cell bootstrap. The four cells are resampled independently with
replacement, as in a repeated cross-section, Algorithm~\ref{alg:plugin} is
recomputed on each of $B$ resamples, and $\widehat{\mathrm{se}}_{\mathrm{boot}}$
is the standard deviation of the $B$ estimates. The interval is
$\Cpi\pm z_{1-\alpha/2}\,\widehat{\mathrm{se}}_{\mathrm{boot}}$. The bootstrap
does not correct the upward bias of $\Cpi$, which motivates the one-step
estimator of Section~\ref{sec:method:ifres}.
Section~\ref{sec:sim} compares the two estimators in simulations.

\begin{algorithm}[htbp]
\caption{Plug-in estimator $\Cpi$}
\label{alg:plugin}
\KwIn{Data $\{W_i=(Y_i,G_i,T_i,L_i)\}_{i=1}^N$.}
\KwOut{Plug-in cost $\Cpi$ and map $\widehat\Tst$.}
Estimate $\widehat F_{gt}(\cdot\mid l)$ and $\widehat G_{11}(\cdot\mid l)$
from the four cells\;
Form $\widehat H$ from \eqref{eq:H} and set
$R_i=G_iY_i+(1-G_i)\widehat H(Y_i,L_i)$ for all $i$ with $T_i=1$\;
Compute $\widehat\Tst(\cdot\mid l_0)$ by the kernel-weighted $L^1$ isotonic
regression \eqref{eq:isotonic} on a grid of $l_0$\;
Set $\Cpi=\widehat\pi_1\widehat A_1+\widehat\pi_0\widehat A_0$, where
$\widehat A_g$ is the mean absolute adjustment of the post-period units in
group $g$\;
\Return{$\Cpi$, $\widehat\Tst$}
\end{algorithm}

\subsection{One-step correction estimation and inference}\label{sec:method:ifres}

The one-step estimator $\Cos$ corrects the plug-in by the influence function of
$C$. The correction is needed because the plug-in is biased upward: estimation
noise in $\widehat H$ enters the cost through an absolute value, so where the
true adjustment is close to zero this noise does not average out. Adding the
average influence function removes the first-order term of this bias. The
influence function must be evaluated on observations held out from nuisance
fitting, because its in-sample mean is close to zero by construction, so a
correction computed on the observations used to fit $\widehat\eta$ does not
remove the bias. The estimates from repeated sample splits are then combined by
median adjustment.

We now state the influence function of $C$ used in step 1.2(b) of
Algorithm~\ref{alg:onestep}. Let $p_T=P(T=1)$.
For an observation $w=(Y_w,G_w,T_w,L_w)$ write
\[
\ell(w)=
\begin{cases}
|\mathcal{T}^{\star}(Y_w\mid L_w)-Y_w|, & G_w=1,\\[2pt]
|\mathcal{T}^{\star}(H(Y_w,L_w)\mid L_w)-Y_w|, & G_w=0,
\end{cases}
\]
and
\[
\omega(y,l)=\sign\bigl(\mathcal{T}^{\star}(H(y,l)\mid l)-y\bigr)\,
\partial_x\mathcal{T}^{\star}(x\mid l)\big|_{x=H(y,l)},
\qquad
\kappa(y,l)=\frac{\omega(y,l)}{g_{11}(H(y,l)\mid l)} .
\]
Write $b_y=F_{00}^{-1}(F_{01}(y\mid l)\mid l)$ and
$r(u,l)=f_{10}(u\mid l)/f_{00}(u\mid l)$.

\begin{proposition}[Influence function]
\label{prop:if}
Under the CIC model of Section~\ref{sec:problem:cic} and the regularity
conditions of Appendix~\ref{app:if}, the influence function of $C(P)$ is
\begin{equation}
\label{eq:if}
\IF(w)=\frac{\ind\{T_w=1\}}{p_T}\bigl(\ell(w)-C\bigr)
+\frac{e_{01}(L_w)}{p_T}\;
\E_{Y\sim F_{01}(\cdot\mid L_w)}\bigl[\kappa(Y,L_w)\,\mathcal S(Y,L_w;w)\bigr],
\end{equation}
where
\[
\mathcal S(Y,l;w)=
\begin{cases}
\dfrac{r(b_Y,l)}{e_{01}(l)}\bigl(\ind\{Y_w\le Y\}-F_{01}(Y\mid l)\bigr), & (G_w,T_w)=(0,1),\\[2.5mm]
-\dfrac{r(b_Y,l)}{e_{00}(l)}\bigl(\ind\{Y_w\le b_Y\}-F_{00}(b_Y\mid l)\bigr), & (G_w,T_w)=(0,0),\\[2.5mm]
\dfrac{1}{e_{10}(l)}\bigl(\ind\{Y_w\le b_Y\}-F_{10}(b_Y\mid l)\bigr), & (G_w,T_w)=(1,0),\\[2.5mm]
-\dfrac{1}{e_{11}(l)}\bigl(\ind\{Y_w\le H(Y,l)\}-G_{11}(H(Y,l)\mid l)\bigr), & (G_w,T_w)=(1,1).
\end{cases}
\]
Each cell piece has conditional mean zero given $(G,T,L)$, so $\E[\IF(W)]=0$.
\end{proposition}

The two terms of \eqref{eq:if} are the two channels through which $P$ enters the
cost. The first is the measure channel, which centers the per-unit cost of each
post-period observation at $C$ and already absorbs the perturbation of the group
shares $\pi_g$. The second is the $H$ channel: the cost depends on all four cells
through the bridge, and a perturbation of any one of them moves every control
unit's target. The ratio $e_{01}/e_{gt}$ is the price of the mismatch between the
cell in which the cost is incurred, $(0,1)$, and the cell in which the perturbed
distribution lives. Appendix~\ref{app:if} derives
Proposition~\ref{prop:if}.

Algorithm~\ref{alg:onestep} summarizes the one-step estimator $\Cos$. Within each repetition, each of the four cells is split into $K$ folds, the plug-in fitted on the other $K-1$ folds is corrected by the held-out average of the influence function \eqref{eq:if}, and the $K$ corrected values are averaged (steps 1.1--1.3). Taking the median over $S$ repetitions (step 2) makes $\Cos$ insensitive to any particular split, and the term $N(\widetilde C^s-\Cos)^2$ in $\widehat\sigma^2$ charges the remaining split-to-split variation to the variance. Step 3 forms the Wald interval $\Cos\pm z_{1-\alpha/2}\widehat\sigma/\sqrt N$.

\begin{algorithm}[htbp]
\caption{Cross-fitted one-step estimator $\Cos$ and interval $\mathrm{CI}_{N,\alpha}$}
\label{alg:onestep}
\KwIn{Significance level $\alpha\in(0,1)$; data $\{W_i\}_{i=1}^N$;
      number of folds $K$; number of repetitions $S$.}
\KwOut{Point estimate $\Cos$, variance estimate $\widehat\sigma^2$,
       interval $\mathrm{CI}_{N,\alpha}$.}

\For{$s=1$ \KwTo $S$}{
  \textbf{1.1} Randomly partition each of the four cells into $K$ folds
  $(\mathcal{I}_k^s)_{k\in[K]}$\;
  \textbf{1.2} \For{$k\in[K]$}{
    \textbf{(a)} Estimate nuisances $\widehat\eta^{(-k),s}$ (conditional CDFs,
    $\widehat H$, densities, $\widehat\Tst$, $(\widehat\Tst)'$) on
    $\mathcal{I}_{(-k)}^s$\;
    \textbf{(b)} Set
    \[
      \widehat C^{(k),s}
      =M\bigl(\widehat\Tst^{(-k),s},\widehat P^{(-k),s}\bigr)
      +\frac{1}{|\mathcal{I}_k^s|}
      \sum_{i\in\mathcal{I}_k^s}
      \mathrm{IF}\bigl(W_i;\widehat\eta^{(-k),s}\bigr).
    \]
  }
  \textbf{1.3} Set $\widetilde C^s=K^{-1}\sum_{k=1}^K\widehat C^{(k),s}$\;
  \textbf{1.4} Compute the variance estimate
  \[
    \widetilde\sigma^{2,s}
    =\frac1N\sum_{k=1}^K\sum_{i\in\mathcal{I}_k^s}
    \Bigl(\mathrm{IF}\bigl(W_i;\widehat\eta^{(-k),s}\bigr)-\overline{\mathrm{IF}}^{\,s}\Bigr)^2,
  \]
  where $\overline{\mathrm{IF}}^{\,s}$ is the mean of the $N$ influence-function
  values in repetition $s$\;
}
\textbf{2.} Median adjustment:
\[
  \Cos=\mathrm{Median}\bigl(\{\widetilde C^s\}_{s=1}^S\bigr),\qquad
  \widehat\sigma^2
  =\mathrm{Median}\bigl(
    \{\widetilde\sigma^{2,s}+N(\widetilde C^s-\Cos)^2\}_{s=1}^S\bigr).
\]
\textbf{3.} Compute the $(1-\alpha)$ interval
\[
  \mathrm{CI}_{N,\alpha}
  =\Bigl[\Cos-z_{1-\alpha/2}\tfrac{\widehat\sigma}{\sqrt N},\;
         \Cos+z_{1-\alpha/2}\tfrac{\widehat\sigma}{\sqrt N}\Bigr].
\]
\end{algorithm}

\section{Simulation}\label{sec:sim}

\subsection{Design}\label{sec:sim:design}

We calibrate the simulation to driver pay in the four cells of the NYC congestion-pricing data. Each trip has miles $L$ and a peak indicator $D$, and its potential outcomes are
\begin{equation}
\label{eq:sim:dgp}
\begin{aligned}
\log Y(t,0) &= a_t+b_tU+\gamma(\log L-\mu_L)+\alpha(D-0.75),\qquad t\in\{0,1\},\\
\log Y(1,1) &= a^\ast+b^\ast U+\gamma(\log L-\mu_L)+\alpha(D-0.75),
\end{aligned}
\end{equation}
where $U\mid G=g\sim\mathcal N(m_g,s_g^2)$ is independent of $(T,L,D)$, $\mu_L=\E[\log L]$, $\gamma=0.40$, and $\alpha=0.15$. We observe $Y(1,1)$ for treated trips at $t=1$ and $Y(t,0)$ otherwise. Each cell has $5{,}000$ independent trips and the same distribution of $(L,D)$, so $e_{gt}(l)=1/4$ and overlap holds. Appendix~\ref{app:sim} gives the parameter values and implementation details.

We consider two regimes.
\begin{itemize}
\item \emph{Null}: $(a^\ast,b^\ast)=(a_1,b_1)$. Then $Y(1,1)=Y(1,0)$ for every trip, the two distributions coincide, and $C=0$.
\item \emph{Alternative}: $(a^\ast,b^\ast)$ is fitted to the observed treated--post cell. For treated trips, the mean of $\log Y(1,1)$ exceeds that of $\log Y(1,0)$ by $0.10$, and $C>0$.
\end{itemize}

In each regime we estimate the cost of two policies.
\begin{itemize}
\item \emph{No covariate} ($C_{\mathrm M,T}$): the bridge and both maps ignore the covariates. Under the alternative, $C=0.314$.
\item \emph{With trip miles} ($C_{\mathrm C,T}$): the bridge $H(\cdot,L)$ depends on $L$, and the treated map is restricted to a single map, $\Tc_1(\cdot\mid l)\equiv\Tc_1$. Under the alternative, $C=0.317$.
\end{itemize}

We run $R=150$ replications. The one-step uses $K=5$ folds and $S=11$ sample splits, with the median-adjusted standard error. The plug-in uses a cell-bootstrap standard error ($B=200$).

\subsection{Results}\label{sec:sim:results}

Table~\ref{tab:sim:main} reports the results.
Without a covariate, the plug-in is biased upward, most strongly under the null: the cost is nonnegative by construction, so at $C=0$ sampling noise does not average out. Its bias there is $0.168$, $2.6$ times its average standard error, and its interval covers in only $7\%$ of replications. The one-step reduces the bias to $0.040$ under the null and $-0.006$ under the alternative, with coverage of $95\%$ and $88\%$. The shortfall under the alternative comes from the standard error, which averages $0.097$ against a Monte Carlo standard deviation of $0.119$.

With trip miles, the conditional bridge is noisier and both estimators are less accurate. The plug-in bias is $0.549$ under the null and $0.341$ under the alternative, and its intervals never cover. The one-step reduces the bias to $-0.044$ and $-0.051$, with coverage of $85.3\%$ and $86\%$. Under the null, the remaining bias exceeds the average standard error.

\begin{table}[htbp]
  \centering
  \caption{Monte Carlo mean, bias, average standard error, and coverage of nominal $95\%$ Wald intervals for the two estimators, $R=150$. The standard error is the cell bootstrap ($B=200$) for the plug-in and the median adjustment for the one-step.
  }
  \label{tab:sim:main}
  \small
  \begin{tabular}{lllrrrr}
    \toprule
    Design & Regime & Estimator & Mean & Bias & Avg.\ SE & Coverage \\
    \midrule
    No covariate ($C_{\mathrm M,T}$)
      & Null ($C=0$)            & Plug-in  & $0.168$ & $0.168$  & $0.064$ & $7.3\%$ \\
      &                         & One-step & $0.040$ & $0.040$  & $0.088$ & $95.3\%$ \\
      & Alternative ($C=0.314$) & Plug-in  & $0.374$ & $0.060$  & $0.089$ & $93.3\%$ \\
      &                         & One-step & $0.308$ & $-0.006$ & $0.097$ & $88.0\%$ \\
    \addlinespace
    With trip miles ($C_{\mathrm C,T}$)
      & Null ($C=0$)            & Plug-in  & $0.549$ & $0.549$  & $0.069$ & $0.0\%$ \\
      &                         & One-step & $0.157$ & $-0.044$  & $0.086$ & $85.3\%$ \\
      & Alternative ($C=0.317$) & Plug-in  & $0.659$ & $0.341$  & $0.077$ & $0.0\%$ \\
      &                         & One-step & $0.267$ & $-0.051$ & $0.090$ & $86.0\%$ \\
    \bottomrule
  \end{tabular}
\end{table}

In the application we therefore base inference on the one-step and report the plug-in as a point estimate only. With covariates, the one-step intervals cover less often than the nominal level, most markedly when the cost is near zero. The simulation has equal cell sizes, whereas the application has about $1.5$ million trips, $83\%$ of post-period trips being treated, so the simulated costs and standard errors are not directly comparable with those in Section~\ref{sec:app}.

\section{Application}\label{sec:app}

\subsection{Background}\label{sec:app:background}

New York's congestion pricing program began on January 5, 2025. It tolls vehicles that enter Manhattan's Central Business District (CBD), the area south of 60th Street. Passenger cars pay once per day: with E-ZPass, \$9 in the peak window (weekdays 5\,a.m.--9\,p.m., weekends 9\,a.m.--9\,p.m.) and \$2.25 overnight \citep{mtacrz}. For-hire vehicles instead pay \$1.50 on every app-based trip that begins, ends, or passes through the zone, at all hours \citep{mtafhv}. The rider pays this charge, but driver pay can still change through demand, speeds, and the mix of trips.

\begin{figure}[htbp]
  \centering
  \includegraphics[width=1\textwidth]{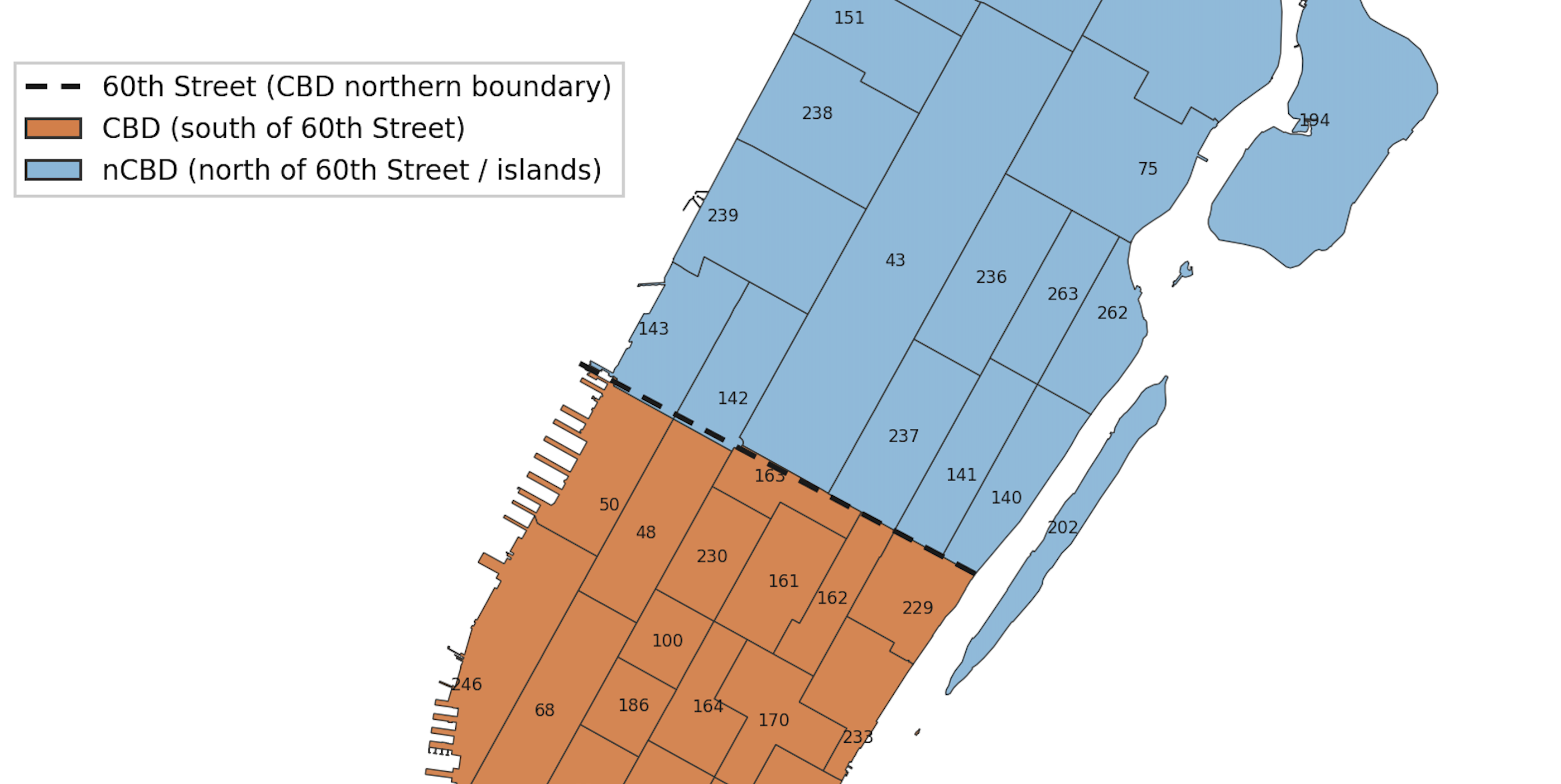}
  \caption{TLC taxi zones around Manhattan's Congestion Relief Zone.
    The dashed line is the CBD boundary (60th Street).
    Orange zones lie inside the CBD and blue zones just outside it.
    The sample uses zones $\{48,50,163,230\}$ (treated) and $\{142,143\}$ (control).}
  \label{fig:app:crz}
\end{figure}

We compare Uber trips that stay inside the CBD with trips that stay inside the neighborhoods just north of it (Figure~\ref{fig:app:crz}), and ask how large a post-period pay adjustment would undo the distributional effect of the policy on driver pay.

\subsection{Data}\label{sec:app:preprocess}

We use the TLC High-Volume For-Hire Vehicle trip records from January 2024 to February 2026; time $1$ starts on January 5, 2025. We keep Uber trips that start and end in the treated area (Clinton, Times Square/Theatre District, Midtown North) or in the control area (Lincoln Square), which gives a repeated cross-section of $N=1{,}524{,}994$ trips. The outcome $Y$ is driver pay per trip in dollars. The covariates are trip miles $L$ and an indicator $D$ for the peak window. With covariates, we drop trips with zero miles and, for $(L,D)$, trips with poor overlap ($1.24\%$), leaving $N=1{,}503{,}712$. Within each group, the distribution of $(L,D)$ changes little between the two periods (Appendix~\ref{app:data:balance}), so we treat it as unchanged.

\subsection{Results}\label{sec:app:results}

We focus on $C_{\mathrm C,TL}$ with $(L,D)$, in which both maps may depend on trip miles and peak status. Table~\ref{tab:app:C} reports its plug-in $\Cpi$ and its one-step $\Cos$, with $K=5$ folds, $S=20$ sample splits, and the median-adjusted standard error (Section~\ref{sec:method:est}). The conditional distributions are estimated in $20$ mileage strata within each peak stratum. Appendix~\ref{app:data:other} reports the other policies; their one-step costs lie between $5.6$ and $7.3$ cents per trip.

\begin{table}[H]
  \centering
  \caption{Cost of the compensation policy $C_{\mathrm C,TL}$ with $(L,D)$ (dollars per trip). The standard error and interval are for the one-step.}
  \label{tab:app:C}
  \begin{tabular}{lcccc}
    \toprule
    Policy & Plug-in $\Cpi$ & One-step $\Cos$ & SE & 95\% CI \\
    \midrule
    $C_{\mathrm C,TL}$, $(L,D)$ & 0.077 & 0.058 & 0.006 & $[0.046,\ 0.071]$ \\
    \bottomrule
  \end{tabular}
\end{table}

The one-step cost is $5.8$ cents per trip, and its interval excludes zero. It lies below the plug-in, as the upward plug-in bias in the simulations predicts. Three features of the policy stand out.

First, the compensation goes to control trips. Let $A_g$ be the mean absolute adjustment of group-$g$ post-period trips, so that $C=\pi_1A_1+\pi_0A_0$. Under the plug-in, $A_0=0.398$ dollars and $A_1=0.011$. Offsetting the policy therefore means raising pay outside the CBD, not lowering it inside. The cost per trip is small because control trips are only $\pi_0=17\%$ of post-period trips.

\begin{figure}[htbp]
  \centering
  \includegraphics[width=0.65\textwidth]{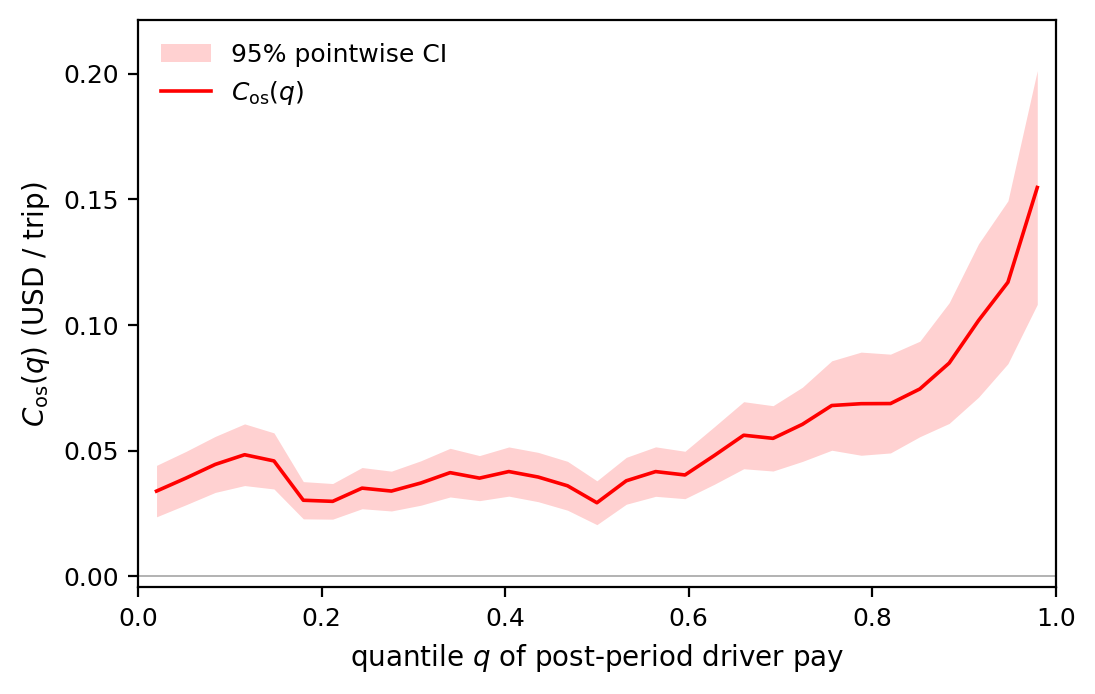}
  \caption{Quantile cost $C(q)=\pi_1A_1(q)+\pi_0A_0(q)$ under $C_{\mathrm C,TL}$, where $A_g(q)$ is the mean absolute adjustment of group-$g$ post-period trips with pay between the $(q-0.01)$ and $(q+0.01)$ quantiles. The plug-in profile is scaled by $\Cos/\Cpi=0.058/0.077$; the curve is a short rolling mean over 31 quantiles. Shaded: pointwise 95\% interval from a cell-wise bootstrap of the plug-in profile ($B=100$), combined with the standard error of $\Cos$.}
  \label{fig:app:Cq}
\end{figure}

Second, the compensation is larger at higher pay quantiles. The quantile cost $C(q)$ in Figure~\ref{fig:app:Cq} is three to five cents below the median and rises to $0.15$ at the top of the pay distribution. An ATE correction shifts every trip by the same amount and cannot reproduce this schedule.

\begin{figure}[htbp]
  \centering
  \includegraphics[width=\textwidth]{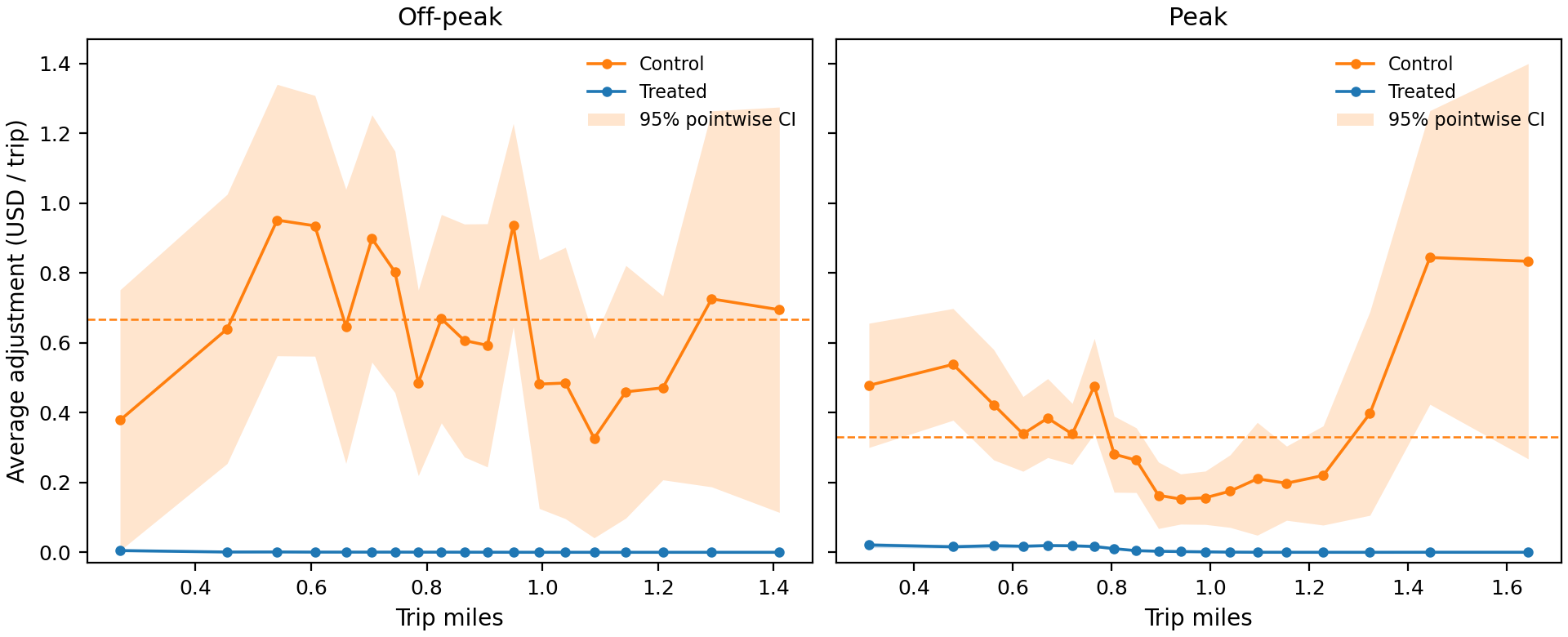}
  \caption{Mean absolute adjustment $A_g(l)$ of group-$g$ post-period trips in the mileage bin containing $l$, $C_{\mathrm C,TL}$ plug-in, 20 equal-count bins per stratum. Shaded: pointwise 95\% bootstrap intervals ($B=200$). Dashed: mean of $A_0(l)$ weighted by control trips. The longest bin, above the 95th percentile of miles, is not shown: off-peak (2.84~mi) control 1.46 $[0.39,\ 2.53]$, treated 0.09 $[0.00,\ 0.19]$; peak (3.25~mi) control 0.98 $[0.46,\ 1.50]$, treated 0.13 $[0.00,\ 0.26]$.}
  \label{fig:app:miles}
\end{figure}

Third, at equal miles, the compensation is larger off-peak. Along trip miles (Figure~\ref{fig:app:miles}), the control adjustment $A_0(l)$ falls with miles and is $0.23$--$0.42$ dollars larger off-peak than at peak (Appendix~\ref{app:data:miles}). Control trips are a smaller share off-peak, so the cost per trip is similar in the two strata. We conjecture that off-peak demand for app-based trips inside the zone rises more, because travelers then have fewer alternatives to driving their own car or taking public transit, and this demand pushes up driver pay. The trip records contain only completed trips and cannot test this conjecture.

\bibliographystyle{plainnat}
\bibliography{ref}

\appendix

\section{Proof of Proposition~\ref{prop:cic}}\label{app:cic}

Fix $l$. For the three untreated cells, $Y_i\mid(G_i,T_i)=(g,t),L_i=l\overset{d}{=}Y_i(t,0)\mid G_i=g,L_i=l$ by Assumption~\ref{ass:cic}(ii), and $Y_i\mid(G_i,T_i)=(1,1),L_i=l\overset{d}{=}Y_i(1,1)\mid G_i=1,L_i=l$.
Since $h$ is unknown, we may normalize $U_i\mid G_i=0,L_i=l\sim\mathrm{Uniform}(0,1)$. Strict monotonicity of $h(\cdot,t,l)$ then gives $h(u,0,l)=F_{00}^{-1}(u\mid l)$ and $h(u,1,l)=F_{01}^{-1}(u\mid l)$.
By the support condition, these hold on the support of $U_i\mid G_i=1,L_i=l$, so
\[
U_i\mid G_i=1,L_i=l \;\overset{d}{=}\; F_{00}(Y_i\mid l)\mid (G_i,T_i)=(1,0),L_i=l,
\]
and
\[
Y_i(1,0)\mid G_i=1,L_i=l = h(U_i,1,l)\mid G_i=1,L_i=l
\;\overset{d}{=}\; F_{01}^{-1}\bigl(F_{00}(Y_i\mid l)\mid l\bigr)\mid (G_i,T_i)=(1,0),L_i=l.
\]
Substituting into \eqref{eq:null} with $g=1$ gives \eqref{eq:null-cic}.

For $g=0$, the CDF of $U_i\mid G_i=1,L_i=l$ is $F_{10}(F_{00}^{-1}(u\mid l)\mid l)$, so $h_1(u,l)=G_{11}^{-1}(F_{10}(F_{00}^{-1}(u\mid l)\mid l)\mid l)$ on the common support. Since $U_i=F_{01}(Y_i(1,0)\mid l)$ for control units,
\[
Y_i(1,1)\mid G_i=0,L_i=l \;\overset{d}{=}\; H(Y_i,l)\mid (G_i,T_i)=(0,1),L_i=l,
\]
with $H$ in \eqref{eq:H}. For either $g$, \eqref{eq:null} holds if and only if $h_1(\cdot,l)=h(\cdot,1,l)$ on the common support, so the conditions for $g=0$ and $g=1$ are equivalent. Omitting $L$ gives \eqref{eq:null-cic-unc}.

\section{Derivation of the influence function}\label{app:if}

This appendix derives Proposition~\ref{prop:if}, first without covariates, then with a covariate entering $\mathcal{T}_0$, and finally with a covariate entering both maps. Throughout, $p_{gt}=P(G=g,T=t)$, $p_T=P(T=1)$, and $\ind_{gt}(w)=\ind\{(G_w,T_w)=(g,t)\}$. The quantities $\ell$, $\omega$, $\kappa$, $r$ and $b_y$ are those of Section~\ref{sec:method:ifres}; without a covariate their argument $l$ is dropped.

\subsection{Influence function without covariates}\label{sec:method:if}

\paragraph{Envelope step.}
Without covariates, $C(P)=\min_{\Tc\uparrow}M(\Tc,P)$ as in \eqref{eq:C} with $L$ omitted, with
\[
M(\Tc,P)=\pi_1\,\E_{Y\sim G_{11}}|\Tc(Y)-Y|
       +\pi_0\,\E_{Y\sim F_{01}}|\Tc(H(Y))-Y|.
\]
The law $P$ enters $M$ through the integrating measures $G_{11}$ and $F_{01}$, through the bridge $H$, and through the shares $\pi_g$, which we hold fixed until the last step.

Perturb $P$ along a direction $\dot P$, with $P_\varepsilon=P+\varepsilon\dot P$. Assuming the minimizer $\Tst$ is unique and $M(\Tc,\cdot)$ is differentiable, Danskin's theorem gives
\[
\partial C[\dot P]=\partial_P M[\dot P]\big|_{\Tc=\Tst}.
\]
The indirect term through $\varepsilon\mapsto\Tst_\varepsilon$ vanishes, so $\Tst$ is held fixed throughout.

With $\Tst$ fixed, put
\[
\psi_1(y)=|\Tst(y)-y|,\qquad
\psi_0(y)=|\Tst(H(y))-y|,
\qquad\text{so that}\qquad
C=\pi_1\!\int\!\psi_1\,dG_{11}+\pi_0\!\int\!\psi_0\,dF_{01}.
\]
Only $\psi_0$ involves $H$, and $\dot\psi_0(y)=\omega(y)\,\dot H(y)$ by the chain rule. The product rule therefore gives a measure channel and an $H$ channel,
\[
\partial C
=\pi_1\!\int\!\psi_1\,d\dot G_{11}+\pi_0\!\int\!\psi_0\,d\dot F_{01}
+\pi_0\,\E_{Y\sim F_{01}}\bigl[\omega(Y)\,\dot H(Y)\bigr].
\]

\paragraph{Differential of the bridge.}
Write the layers of $H$ as
\[
a=F_{01}(x),\qquad b=F_{00}^{-1}(a),\qquad c=F_{10}(b),\qquad H(x)=G_{11}^{-1}(c).
\]
A CDF layer contributes its perturbation directly. An inverse layer contributes
\[
\delta(F^{-1})(u)=-\frac{\dot F\bigl(F^{-1}(u)\bigr)}{f\bigl(F^{-1}(u)\bigr)},
\]
which follows from differentiating $F_\varepsilon\bigl(F_\varepsilon^{-1}(u)\bigr)=u$ at $\varepsilon=0$. Each layer is perturbed both in the map and in its moving input, so
\[
\dot a=\dot F_{01}(x),\qquad
\dot b=\frac{\dot a-\dot F_{00}(b)}{f_{00}(b)},\qquad
\dot c=\dot F_{10}(b)+f_{10}(b)\,\dot b,\qquad
\dot H(x)=\frac{\dot c-\dot G_{11}(H(x))}{g_{11}(H(x))}.
\]
Substituting $\dot b$ and $\dot c$,
\[
\dot H(x)=\frac{1}{g_{11}(H(x))}
\left[\dot F_{10}(b)
+\frac{f_{10}(b)}{f_{00}(b)}\bigl(\dot F_{01}(x)-\dot F_{00}(b)\bigr)
-\dot G_{11}(H(x))\right],
\qquad b=F_{00}^{-1}(F_{01}(x)).
\]

\paragraph{Point-mass contamination.}
To obtain the influence function, take the direction induced by a single observation $w=(Y_w,G_w,T_w)$:
\[
P_\varepsilon=(1-\varepsilon)P+\varepsilon\delta_w,
\qquad
\IF[\theta](w)=\frac{d}{d\varepsilon}\Big|_{\varepsilon=0^+}\theta(P_\varepsilon).
\]
Consider a conditional mean $\theta=\E[\psi(Y)\mid (G,T)=(g,t)]=N/D$ with $N=\E_P[\psi(Y)\ind_{gt}]$ and $D=p_{gt}$. Both are linear in $P$, so the quotient rule gives
\begin{equation}
\IF[\theta](w)=\frac{\ind_{gt}(w)}{p_{gt}}\bigl(\psi(Y_w)-\theta\bigr).
\tag{$\ast$}\label{eq:star}
\end{equation}
With $\psi(y')=\ind\{y'\le y\}$ this yields
\[
\dot F_{gt}(y;w)=\frac{\ind_{gt}(w)}{p_{gt}}
\bigl(\ind\{Y_w\le y\}-F_{gt}(y)\bigr),
\]
and similarly for $\dot G_{11}(\cdot;w)$.

For the measure channel, apply \eqref{eq:star} with $\psi=\psi_1$, $\theta=A_1:=\E_{G_{11}}\psi_1$ and with $\psi=\psi_0$, $\theta=A_0:=\E_{F_{01}}\psi_0$. Since $p_{11}=\pi_1p_T$ and $p_{01}=\pi_0p_T$, the two terms combine into
\[
\IF_{\mathrm{meas}}(w)
=\frac{\ind\{T_w=1\}}{p_T}\Bigl(\ell(w)-A_{G_w}\Bigr).
\]
For the $H$ channel, substitute $\dot F_{gt}(\cdot\,;w)$ into the bridge differential. The indicator $\ind_{gt}(w)$ keeps only the term of the cell that contains $w$, so
\[
\IF_{H}(w)=\pi_0\,\E_{Y\sim F_{01}}\bigl[\kappa(Y)\,S(Y;w)\bigr],
\qquad
S(Y;w)=
\begin{cases}
r(b_Y)\,\dot F_{01}(Y;w), & (G_w,T_w)=(0,1),\\[4pt]
-r(b_Y)\,\dot F_{00}(b_Y;w), & (G_w,T_w)=(0,0),\\[4pt]
\dot F_{10}(b_Y;w), & (G_w,T_w)=(1,0),\\[4pt]
-\dot G_{11}(H(Y);w), & (G_w,T_w)=(1,1).
\end{cases}
\]

\paragraph{Group shares.}
So far the shares $\pi_g=P(G=g\mid T=1)$ were held fixed. Since $C=\pi_1A_1+\pi_0A_0$, the product rule adds the term $A_1\dot\pi_1+A_0\dot\pi_0$. Each $\pi_g=\E[\ind\{G=g\}\mid T=1]$ is a conditional mean, so \eqref{eq:star} with conditioning event $\{T=1\}$ gives
\[
\dot\pi_g(w)=\frac{\ind\{T_w=1\}}{p_T}\bigl(\ind\{G_w=g\}-\pi_g\bigr),
\]
and therefore
\[
\IF_{\pi}(w)
=\frac{\ind\{T_w=1\}}{p_T}\Bigl[A_1\bigl(\ind\{G_w=1\}-\pi_1\bigr)+A_0\bigl(\ind\{G_w=0\}-\pi_0\bigr)\Bigr]
=\frac{\ind\{T_w=1\}}{p_T}\bigl(A_{G_w}-C\bigr).
\]
Adding $\IF_{\mathrm{meas}}$, the cell mean $A_{G_w}$ cancels:
\[
\IF_{\mathrm{meas}}(w)+\IF_{\pi}(w)=\frac{\ind\{T_w=1\}}{p_T}\bigl(\ell(w)-C\bigr).
\]
The influence function is therefore
\[
\IF(w)=\frac{\ind\{T_w=1\}}{p_T}\bigl(\ell(w)-C\bigr)+\IF_{H}(w),
\]
which is \eqref{eq:if} with $e_{gt}(l)\equiv p_{gt}$.

\subsection{Influence function with a covariate entering
\texorpdfstring{$\mathcal{T}_0$}{T0}}\label{sec:method:cov}

The data are $W=(Y,G,T,L)$, the bridge is $H(x,l)$ in \eqref{eq:H}, and $\Tst$ minimizes \eqref{eq:C} over a single nondecreasing map, $\Tc(\cdot\mid l)\equiv\Tc$ for all $l$; the optimal value is $C_{\mathrm C,T}$. Expectations $\E[\cdot\mid g,t]$ are over the joint law of $(Y,L)$ in cell $(g,t)$.

Since $L$ may be continuous, point-mass contamination cannot be applied to the conditional CDFs: the functional $F_{gt}(y\mid l)$ conditions on the null event $\{L=l\}$ and is not pathwise differentiable along $P_\varepsilon=(1-\varepsilon)P+\varepsilon\delta_w$. We therefore perturb $P$ along a regular parametric submodel $P_\lambda$ with bounded mean-zero score $S(W)$ at $\lambda=0$. The score decomposes as $S(W)=S(G,T,L)+S(Y\mid G,T,L)$ with $\E[S(Y\mid G,T,L)\mid G,T,L]=0$. We identify $\IF$ from the representation $\partial_\lambda C(P_\lambda)\big|_0=\E[\IF(W)\,S(W)]$, which must hold for every $S$.

\paragraph{Measure and $\pi$ channels.}
The envelope step of Section~\ref{sec:method:if} applies with $\lambda$ in place of $\varepsilon$, so $\Tst$ is again held fixed. Put $\psi_1(y)=|\Tst(y)-y|$, $\psi_0(y,l)=|\Tst(H(y,l))-y|$, $A_1=\E[\psi_1(Y)\mid 1,1]$ and $A_0=\E[\psi_0(Y,L)\mid 0,1]$, so that $C=\pi_1A_1+\pi_0A_0$. As before, $\partial_\lambda C(P_\lambda)\big|_0$ is the sum of the measure and $\pi$ channels, computed with $H$ fixed, and the $H$ channel
\begin{equation}
\label{eq:H-channel}
\pi_0\,\E\bigl[\omega(Y,L)\,\dot H(Y,L)\mid 0,1\bigr].
\end{equation}
The functionals $A_1$, $A_0$ and $\pi_g$ condition only on positive-probability cells, so point-mass contamination remains valid for them. The last two steps of Section~\ref{sec:method:if} apply with $\psi_0(Y_w,L_w)$ in place of $\psi_0(Y_w)$ and give
\begin{equation}
\label{eq:meas}
\IF_{\mathrm{meas}}(w)+\IF_{\pi}(w)=\frac{\ind\{T_w=1\}}{p_T}\bigl(\ell(w)-C\bigr).
\end{equation}

\paragraph{Bridge differential and score representation.}
For fixed $l$, all four layers of $H(\cdot,l)$ are univariate maps, so the bridge differential of Section~\ref{sec:method:if} applies pointwise in $l$:
\begin{equation}
\label{eq:Hdot}
\dot H(x,l)=\frac{1}{g_{11}(H(x,l)\mid l)}\Bigl[\dot F_{10}(b\mid l)+r(b,l)\bigl(\dot F_{01}(x\mid l)-\dot F_{00}(b\mid l)\bigr)-\dot G_{11}(H(x,l)\mid l)\Bigr],
\end{equation}
with $b=F_{00}^{-1}(F_{01}(x\mid l)\mid l)$. The perturbations $\dot F_{gt}(\cdot\mid l)$ are now derivatives along the submodel. Write
\[
F_{gt,\lambda}(y\mid l)=\int \ind\{\tilde y\le y\}\,p_\lambda(\tilde y\mid g,t,l)\,d\tilde y,
\qquad
p_\lambda(\tilde y\mid g,t,l)=p(\tilde y\mid g,t,l)\bigl(1+\lambda\,S(\tilde y\mid g,t,l)\bigr).
\]
Only the within-cell component $S(Y\mid G,T,L)$ of the score moves the conditional density; the component $S(G,T,L)$ rescales the whole cell and leaves within-cell proportions unchanged. Collecting the coefficient of $\lambda$,
\begin{equation}
\label{eq:cdf-score}
\dot F_{gt}(y\mid l)=\E\bigl[S(Y\mid G,T,L)\bigl(\ind\{Y\le y\}-F_{gt}(y\mid l)\bigr)\,\big|\,g,t,l\bigr],
\end{equation}
and likewise for $\dot G_{11}$. Subtracting $F_{gt}(y\mid l)$ changes nothing, because the score has conditional mean zero, and it makes the bracket itself mean zero given $(g,t,l)$.

\paragraph{$H$ channel.}
Since $\omega=\kappa\,g_{11}(H\mid\cdot)$, substituting \eqref{eq:Hdot} into \eqref{eq:H-channel} cancels the factor $g_{11}$ and leaves four terms, one per perturbed distribution:
\begin{equation}
\label{eq:four-terms}
\begin{aligned}
&\pi_0\,\E\bigl[\kappa\,\dot F_{10}(b_Y\mid L)\mid 0,1\bigr]
+\pi_0\,\E\bigl[\kappa\,r\,\dot F_{01}(Y\mid L)\mid 0,1\bigr]\\
&\qquad-\pi_0\,\E\bigl[\kappa\,r\,\dot F_{00}(b_Y\mid L)\mid 0,1\bigr]
-\pi_0\,\E\bigl[\kappa\,\dot G_{11}(H(Y,L)\mid L)\mid 0,1\bigr],
\end{aligned}
\end{equation}
where $\kappa=\kappa(Y,L)$, $r=r(b_Y,L)$, and $b_Y=F_{00}^{-1}(F_{01}(Y\mid L)\mid L)$. In every term the outer expectation is over cell $(0,1)$, where the cost is incurred, while the perturbed distribution belongs to its own cell. The four terms are handled in the same way, and we carry out the $F_{00}$ term.

First, substitute \eqref{eq:cdf-score} at $y=b_Y$, with $\tilde Y$ the variable of the inner cell $(0,0)$, fix $l$, and exchange the two integrals by Fubini's theorem. Define
\[
h_{00}(\tilde y,l)=\int \kappa(y,l)\,r(b_y,l)\bigl(\ind\{\tilde y\le b_y\}-F_{00}(b_y\mid l)\bigr)\,F_{01}(dy\mid l),
\]
which satisfies $\E[h_{00}(\tilde Y,L)\mid 0,0,L]=0$ by the centering in \eqref{eq:cdf-score}. The $F_{00}$ term becomes
\[
-\pi_0\,\E_{L\mid 0,1}\bigl[\,\E[S(\tilde Y\mid 0,0,L)\,h_{00}(\tilde Y,L)\mid 0,0,L]\,\bigr].
\]

Second, change the $L$-measure. The outer $L$ follows the cell-$(0,1)$ law, while the inner expectation conditions on cell $(0,0)$. Let $\pi_{L\mid gt}$ be the density of $L$ in cell $(g,t)$. By Bayes' rule,
$\pi_{L\mid 01}(l)/\pi_{L\mid 00}(l)=\bigl(e_{01}(l)/e_{00}(l)\bigr)(p_{00}/p_{01})$.
Re-expressing the outer expectation under $\pi_{L\mid 00}$, writing the cell conditioning as $\ind\{0,0\}/p_{00}$, and using $p_{01}=\pi_0 p_T$, the $F_{00}$ term becomes
\begin{align*}
&-\pi_0\,\frac{p_{00}}{p_{01}}\,\E_{L\mid 0,0}\Bigl[\frac{e_{01}(L)}{e_{00}(L)}\,\E[S(\tilde Y\mid 0,0,L)\,h_{00}(\tilde Y,L)\mid 0,0,L]\Bigr]\\
&\qquad=-\frac{1}{p_T}\,\E\Bigl[\ind\{(G,T)=(0,0)\}\,\frac{e_{01}(L)}{e_{00}(L)}\,S(Y\mid G,T,L)\,h_{00}(Y,L)\Bigr],
\end{align*}
where the last expectation is unconditional over $W$.

Third, upgrade the score. Replacing $S(Y\mid G,T,L)$ by the full score $S(W)=S(G,T,L)+S(Y\mid G,T,L)$ adds the term
$\E[\ind\{0,0\}\,(e_{01}/e_{00})(L)\,S(G,T,L)\,h_{00}(Y,L)]$, which vanishes because $\E[h_{00}(Y,L)\mid 0,0,L]=0$. Hence the $F_{00}$ term equals
\[
\E\Bigl[S(W)\times\Bigl(-\frac{1}{p_T}\,\frac{e_{01}(L)}{e_{00}(L)}\,\ind\{(G,T)=(0,0)\}\,h_{00}(Y,L)\Bigr)\Bigr],
\]
and the factor multiplying $S(W)$ is the contribution of the $F_{00}$ term to the influence function. The $F_{01}$, $F_{10}$ and $G_{11}$ terms of \eqref{eq:four-terms} follow the same three steps with inner cells $(0,1)$, $(1,0)$, $(1,1)$ and evaluation points $Y$, $b_Y$, $H(Y,L)$. For $F_{01}$ the outer and inner cells coincide and the measure-change ratio is one.

Summing the four contributions and adding \eqref{eq:meas} gives \eqref{eq:if} with $\Tst(\cdot\mid l)\equiv\Tst$. Each cell piece of $\mathcal S$ has conditional mean zero given $(G,T,L)$, so $\E[\IF(W)]=0$.

\subsection{Influence function with a covariate entering
\texorpdfstring{$\mathcal{T}_0$ and $\mathcal{T}_1$}{T0 and T1}}\label{sec:method:covT1}

We now index the treated map by the covariate, so the target is $C_{\mathrm C,TL}=C(P)$ in \eqref{eq:C}. The nuisances are those of Section~\ref{sec:method:cov} with $\Tst(\cdot)$ replaced by the family $\Tst(\cdot\mid l)$, each slice solving the conditional program at $L=l$. We impose the following condition, under which the envelope argument applies slicewise and the derivative can be integrated over $l$.

\begin{assumption}[Regularity of the slicewise transport map]
\label{as:local-T}
For each $l$ the minimizer $\mathcal{T}^{\star}(\cdot\mid l)$ is unique; the map
$l\mapsto\mathcal{T}^{\star}(\cdot\mid l)$ is Lipschitz; and the pointwise
envelope derivative is uniformly dominated in $l$, so that differentiation in
$\lambda$ and integration over $l$ may be exchanged.
\end{assumption}

At the optimum, $C(l;P)=\E[\ell(W)\mid T=1,L=l]$, so by \eqref{eq:C-T1}
\[
C_{\mathrm C,TL}=\E\bigl[C(L;P)\mid T=1\bigr]=\E\bigl[\ell(W)\mid T=1\bigr].
\]
The covariate is integrated out: the target conditions only on the positive-probability event $\{T=1\}$. Point-mass contamination therefore remains valid for the measure and $\pi$ channels and yields \eqref{eq:meas} with the present $\ell$. The weight channel generated by the outer average over $L$ is already contained in that expression, as the $\pi$ channel was in the covariate-free case.

For the $H$ channel, Assumption~\ref{as:local-T} justifies the slicewise envelope argument, so $\Tst(\cdot\mid l)$ is held fixed at each $l$. The bridge differential \eqref{eq:Hdot}, the score representation \eqref{eq:cdf-score}, and the three steps of Section~\ref{sec:method:cov} do not depend on the $l$-indexing. The prefactors are unchanged, since $\pi_0\,\pi_{L\mid 01}(l)=\pi_0(l)\,\pi_{L\mid T=1}(l)$ by Bayes' rule, where $\pi_0(l)=P(G=0\mid T=1,L=l)$ and $\pi_{L\mid T=1}$ is the post-period density of $L$. The influence function is therefore \eqref{eq:if}, with $\ell$, $\omega$ and $\kappa$ evaluated at the slice $L_w$.

For the one-step estimator, the slicewise map must also satisfy $\|\widehat{\mathcal{T}}^{\star}-\mathcal{T}^{\star}\|=o_P(N^{-1/4})$. Since the slices are fitted on $R=GY+(1-G)\widehat H(Y,L)$, this is a joint condition on the bridge and the slicewise isotonic estimator.

\section{Simulation details}\label{app:sim}

\paragraph{Parameters.}
For each cell we fit a log-normal law to driver pay by matching its first two moments. Table~\ref{tab:sim:calib} gives the fitted log-mean $\mu_{gt}$ and log-standard deviation $\sigma_{gt}$. In every cell, $L$ is log-normal with mean $1.05$ and standard deviation $0.55$, and $D$ is Bernoulli with probability $0.75$, independent of $L$. We set the coefficients in \eqref{eq:sim:dgp} so that $\log Y$ in cell $(g,t)$ has mean $\mu_{gt}$ and, given $(L,D)$, variance $\sigma_{gt}^2-\gamma^2\sigma_L^2$, where $\sigma_L$ is the standard deviation of $\log L$; under the null, the treated--post cell instead follows from the other three. With the normalization $(m_0,s_0)=(0,1)$, this gives $(m_1,s_1)=(0.408,0.776)$, $(a_0,b_0)=(1.802,0.866)$, $(a_1,b_1)=(1.691,0.928)$, and, under the alternative, $(a^\ast,b^\ast)=(1.804,0.889)$.

\begin{table}[H]
  \centering
  \caption{Calibrated log-normal parameters of driver pay by cell.}
  \label{tab:sim:calib}
  \begin{tabular}{lcccc}
    \toprule
    & Control, pre & Control, post & Treated, pre & Treated, post \\
    \midrule
    $\mu_{gt}$    & $1.802$ & $1.691$ & $2.156$ & $2.167$ \\
    $\sigma_{gt}$ & $0.889$ & $0.949$ & $0.701$ & $0.718$ \\
    \bottomrule
  \end{tabular}
\end{table}

\paragraph{True costs.}
We compute the true costs with the exact bridge implied by \eqref{eq:sim:dgp} on $400{,}000$ trips per cell. The null holds given $(L,D)$, but neither policy conditions on $D$, so the null costs are not exactly zero: they are $0.005$ without a covariate and below $0.001$ with trip miles. We take both to be zero.

\paragraph{Nuisance estimation.}
Without a covariate, we estimate the densities with Gaussian kernels on the log scale. With trip miles, we estimate the conditional CDFs by empirical CDFs within $12$ data-adaptive mileage strata, that is, the estimator of Section~\ref{sec:method:kernel} with the kernel replaced by the stratum indicator, and the conditional densities by two-dimensional kernels on $(\log y,l)$.

\section{Application details}\label{app:data}

\subsection{Sample construction}\label{app:data:sample}

Table~\ref{tab:app:sample} reports the cell sizes. The unconditional sample requires positive \texttt{driver\_pay}; specifications with covariates also require \texttt{trip\_miles}$>0$.

\begin{table}[H]
  \centering
  \caption{Cell sizes. $n_{gt}$ counts trips in group $g$ ($1=$ treated) and period $t$ ($1=$ post).}
  \label{tab:app:sample}
  \begin{tabular}{lrrrrr}
    \toprule
    Sample & $n_{00}$ & $n_{01}$ & $n_{10}$ & $n_{11}$ & $N$ \\
    \midrule
    Uber, \texttt{driver\_pay}$>0$ & 114{,}541 & 135{,}328 & 605{,}490 & 669{,}635 & 1{,}524{,}994 \\
    $+$ \texttt{trip\_miles}$>0$    & 114{,}317 & 135{,}131 & 604{,}466 & 668{,}732 & 1{,}522{,}646 \\
    \bottomrule
  \end{tabular}
\end{table}

\subsection{Covariate balance}\label{app:data:balance}

\begin{figure}[H]
  \centering
  \includegraphics[width=0.9\textwidth]{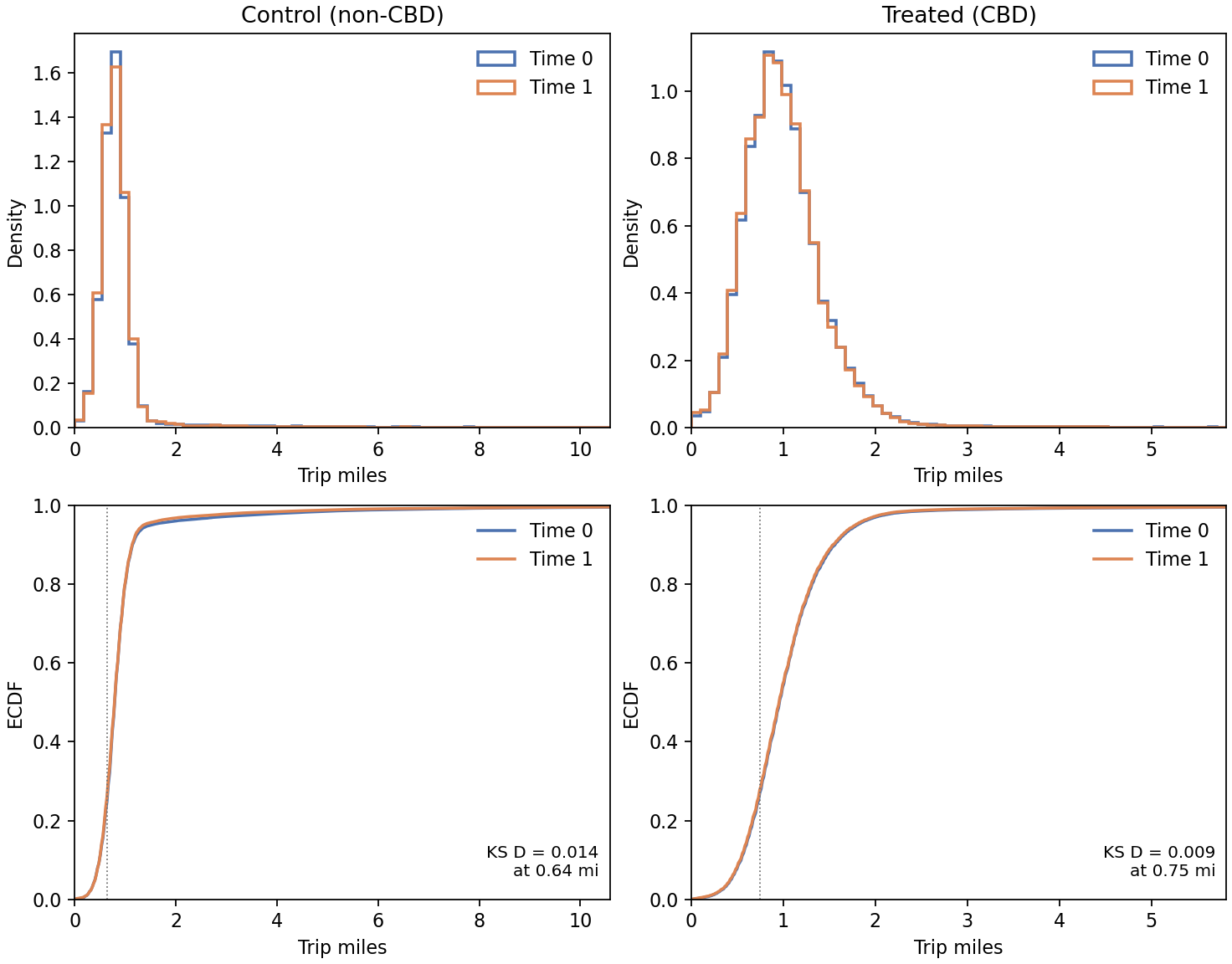}
  \caption{Trip miles before (time $0$) and after (time $1$) the policy, within the control area (left) and the treated area (right). Top: histograms. Bottom: empirical CDFs; the dotted line marks where the Kolmogorov--Smirnov distance $D$ is attained.}
  \label{fig:app:miles-balance}
\end{figure}

\begin{figure}[H]
  \centering
  \includegraphics[width=0.55\textwidth]{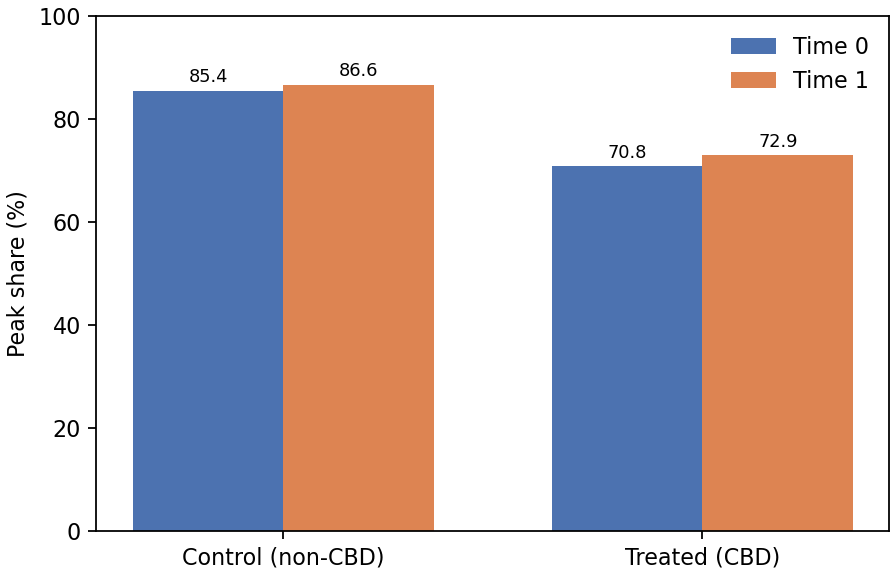}
  \caption{Share of peak trips before (time $0$) and after (time $1$) the policy, within the control and the treated area.}
  \label{fig:app:peak-balance}
\end{figure}

Conditioning the bridge on $(L,D)$ requires each group's covariate distribution to be the same at time $0$ and time $1$. Figure~\ref{fig:app:miles-balance} plots the distribution of miles in each period. The two distributions are similar in both areas: between the $10\%$ and $90\%$ quantiles, miles shift by at most $0.02$. The peak share is also similar (Figure~\ref{fig:app:peak-balance}): it rises from $85.4\%$ to $86.6\%$ in the control area and from $70.8\%$ to $72.9\%$ in the treated area. The one visible change is in the far right tail, where the $99\%$ quantile of miles falls from $6.64$ to $5.59$ in the control area and from $3.16$ to $2.87$ in the treated area. We therefore treat the distribution of $(L,D)$ as unchanged within each group.

\subsection{Other policies}\label{app:data:other}

Table~\ref{tab:app:C-all} reports the cost of all four policies. Every one-step estimate lies below its plug-in, as the upward plug-in bias in the simulations predicts (Section~\ref{sec:sim:results}).

\begin{table}[H]
  \centering
  \caption{Compensation policy cost (dollars per trip). $L$: trip miles; $D$: peak indicator. The standard error and interval are for the one-step.}
  \label{tab:app:C-all}
  \begin{tabular}{lcccc}
    \toprule
    Policy & Plug-in $\Cpi$ & One-step $\Cos$ & SE & 95\% CI \\
    \midrule
    $C_{\mathrm M,T}$ & 0.081 & 0.073 & 0.046 & $[-0.018,\ 0.163]$ \\
    $C_{\mathrm C,T}$, $L$ & 0.072 & 0.063 & 0.006 & $[0.051,\ 0.076]$ \\
    $C_{\mathrm C,T}$, $(L,D)$ & 0.076 & 0.056 & 0.007 & $[0.043,\ 0.069]$ \\
    $C_{\mathrm C,TL}$, $(L,D)$ & 0.077 & 0.058 & 0.006 & $[0.046,\ 0.071]$ \\
    \bottomrule
  \end{tabular}
\end{table}

Without covariates ($C_{\mathrm M,T}$), the cost again falls on control trips (Section~\ref{app:data:Cq}). The one-step interval includes zero because the estimated density $g_{11}$ is near zero in a few sample splits, which inflates the median-adjusted standard error. With covariates, the intervals exclude zero.

With $(L,D)$, the estimates of $C_{\mathrm C,TL}$ are slightly above those of $C_{\mathrm C,T}$, although $C_{\mathrm C,TL}\le C_{\mathrm C,T}$ in the population, because a single treated map is one feasible choice of the family $\Tc(\cdot\mid l)$. The gap is approximation error in the local fit. The kernel-weighted problem \eqref{eq:isotonic} minimizes a smoothed objective at each grid point, not the unweighted sample cost in the tables, so the fitted local maps need not attain the in-sample minimum. The plug-in gap is $0.001$, with a standard error of $0.002$ from a paired cell bootstrap ($B=100$) that refits both policies on each resample. The one-step gap is $0.002$, well within the standard error of either estimate.

\subsection{Quantile profiles}\label{app:data:Cq}

Table~\ref{tab:app:Cq-cond} reports the plug-in $C(q)$ at five quantiles. Without covariates, the treated adjustment is zero at nearly all quantiles, and $C(q)=\pi_0|\theta_0(q)|$ rises from $2.7$ cents at $q=0.10$ to $14.6$ cents at $q=0.90$. In a cell-wise bootstrap ($B=100$), the slope of $\theta_0(q)$ on $q\in\{0.05,0.10,\dots,0.95\}$ is $0.91$ dollars ($95\%$ interval $[0.73,\ 1.15]$), while the slope of $\theta_1(q)$ is $0.003$ ($[0.000,\ 0.007]$). Relative to $C_{\mathrm M,T}$, conditioning moves part of the cost from the upper tail toward low pay.

\begin{table}[H]
  \centering
  \caption{Plug-in $C(q)$ by policy (dollars per trip).}
  \label{tab:app:Cq-cond}
  \begin{tabular}{ccccc}
    \toprule
    $q$ & $C_{\mathrm M,T}$ & $C_{\mathrm C,T}$, $L$ & $C_{\mathrm C,T}$, $(L,D)$
        & $C_{\mathrm C,TL}$, $(L,D)$ \\
    \midrule
    0.10 & 0.027 & 0.046 & 0.065 & 0.069 \\
    0.25 & 0.032 & 0.045 & 0.060 & 0.048 \\
    0.50 & 0.044 & 0.033 & 0.038 & 0.039 \\
    0.75 & 0.095 & 0.089 & 0.083 & 0.093 \\
    0.90 & 0.146 & 0.107 & 0.108 & 0.124 \\
    \bottomrule
  \end{tabular}
\end{table}

\subsection{Control adjustment along miles}\label{app:data:miles}

On control trips below the within-stratum $95$th percentile of miles, we regress the absolute adjustment on a cubic in miles, separately by peak stratum, with HC0 standard errors. A Wald test that the quadratic and cubic terms are zero rejects in both strata, under both $C_{\mathrm C,T}$ and $C_{\mathrm C,TL}$ with $(L,D)$ ($\chi^2_2\ge150$, $p<10^{-32}$). From $0.5$ to $1.2$ miles, the fitted $A_0(l)$ falls from about $0.75$ to $0.42$ dollars off-peak and from about $0.5$ to $0.20$ at peak. At equal miles, off-peak exceeds peak by $0.23$--$0.42$ dollars, with the largest gap near $0.8$ miles. Over all control trips, $A_0$ is $0.69$ dollars off-peak and $0.35$ at peak, and the control share of post-period trips is $0.09$ and $0.19$, so the cost per trip is $0.070$ off-peak and $0.079$ at peak. The regression sample ends near $1.3$ miles, so it does not cover the rise of $A_0(l)$ at peak in the longer bins of Figure~\ref{fig:app:miles}.

\end{document}